\documentclass{scrartcl}
\KOMAoptions{paper=letter}

\usepackage{fix-cm}
\usepackage[utf8]{inputenc}
\usepackage[T1]{fontenc}
\usepackage{microtype,xspace}
\usepackage{amssymb,amsmath,amsthm}
\usepackage[hidelinks]{hyperref}
\usepackage[round]{natbib}
\usepackage{calc,nicefrac}
\usepackage{tikz}
\usetikzlibrary{positioning,arrows,shapes,decorations,calc,fit,arrows.meta,colorbrewer}
\usepackage{colortbl,booktabs}
\usepackage{cleveref}
\usepackage{array,graphicx,xcolor,enumitem,tabularx}
\usepackage{wrapstuff}

\usepackage{lmodern}
\usepackage[margin=1in]{geometry}
\usepackage{algorithm}
\usepackage[noend]{algpseudocode}
\usetikzlibrary{shapes.geometric,decorations.pathreplacing}
\usepackage{pgfplots}
\pgfplotsset{compat=1.18}

\date{}
\theoremstyle{definition}
\newtheorem{definition}{Definition}

\theoremstyle{plain}
\newtheorem{theorem}{Theorem}
\newtheorem{lemma}{Lemma}
\newtheorem{proposition}{Proposition}
\newtheorem{corollary}{Corollary}

\newtheoremstyle{bfnote}
{}{}%
{}{}%
{\bfseries}{.}%
{ }%
{\thmname{#1}\thmnumber{ #2}\thmnote{\textnormal{ (#3)}}}
\theoremstyle{bfnote}

\newtheorem{claim}{Claim}
\theoremstyle{plain}
\crefname{claim}{Claim}{Claims}
\crefname{algorithm}{Algorithm}{Algorithms}

\newcommand{\Omit}[1]{} 

\newcommand{\Committees}{\mathcal{W}}

\newcommand{\E}{\mathbb E}
\newcommand{\Prb}{\mathbb P}
\newcommand{\pos}[1]{(#1)_+}

\hypersetup{
  pdftitle  = {Efficient and Proportional Approval Ranking},
  pdfauthor = {Patrick Becker and Fabian Frank}
}

\title{Efficient and Proportional Approval Ranking}
\author{Patrick Becker and Fabian Frank\\ Technical University of Munich}

\begin{document}
\maketitle

\begin{abstract}
    An approval ranking orders candidates based on voters' approval ballots, with its top $k$ forming a winning committee of that size. We ask whether every committee along a single ranking can satisfy both justified representation (JR) and Pareto optimality (PO). We call these requirements \emph{prefix-JR} and \emph{prefix-PO}, respectively, and show that some approval profile admits no ranking satisfying both.
        
    With weak Pareto optimality (wPO), we give a polynomial-time algorithm that computes a ranking satisfying prefix-JR and prefix-wPO for every approval profile. The iterative algorithm combines coverage of unrepresented voters with weighted approval scores derived from a minimax program.
    While it remains open whether every profile admits a ranking satisfying proportional justified representation (PJR) and wPO, the prefix versions of extended justified representation (EJR) and wPO are incompatible.
\end{abstract}

\section{Introduction}
In approval-based committee elections, we aim to select a committee of size $k$ from a set $C$ of $m$ candidates, based on the approval ballots of a set $N$ of $n$ voters. In this paper, we study \emph{committee-monotonic} (CM) voting rules, which link winning committees across sizes by inclusion. Every winning committee can be enlarged or reduced by one candidate to obtain a winning committee at the corresponding size. The order in which candidates join induces a ranking in which the first $k$ candidates form the winning committee of size $k$. We are therefore interested in the properties of \emph{ranking correspondences} that assign a non-empty set of candidate rankings to each approval profile.

Committee monotonicity is essential in various situations. Whenever the committee size is not known in advance, or seats are filled one at a time, we are effectively interested in determining a candidate ranking. Consider, for example, a hiring committee that ranks applicants before it knows how many positions it can fill. Once the number of positions is confirmed, it can make offers to the highest-ranked applicants.
Moreover, committee monotonicity can be seen as a natural consistency requirement: a candidate who wins at some size should not lose merely because more seats become available.

A candidate ranking gives a committee at every size $k$, raising the question of what makes those committees desirable. We focus on proportional representation, a central goal in approval-based committee elections. The weakest of the three proportionality axioms is \emph{justified representation} (JR), which is implied by both \emph{proportional justified representation} (PJR) and \emph{extended justified representation} (EJR) \citep{ABC+17a, SFE+17a}.
These axioms use the quota $n/k$, which varies with the committee size $k$. We seek a single ranking that works for every size. This leads to their \emph{prefix variants} \citep{SLB+17a}, which require the corresponding axiom to hold for every prefix of length $k=1,\ldots,m$ at the quota $n/k$.
Sequential Phragmén satisfies PJR and selects candidates one at a time, so its selection order yields a ranking satisfying prefix-PJR \citep{BFJL24a}. Whether every approval profile admits a ranking satisfying prefix-EJR remains a central open question \citep{LaSk23a}. 

We also ask whether the committees along a ranking make efficient use of the available seats. More formally, a ranking satisfies \emph{prefix Pareto optimality} (prefix-PO) if, at every size $k$, no other size-$k$ committee gives every voter at least as many approved candidates and some voter strictly more. A representative body is difficult to justify to the electorate when the same seats could be filled in a way that improves representation for some voters while preserving it for everyone else.
Every approval profile admits a ranking satisfying the prefix-PO condition, as the family of fractionally Pareto-optimal committees satisfies committee monotonicity \citep{becker2026frac}.

\begin{wrapstuff}[r,type=table,width=.34\linewidth,leftsep=1em, top=2]
  \centering
  \small
  \setkomafont{caption}{\small}
  \setcapindent{0pt}
  \setlength{\tabcolsep}{4pt}
    \caption{Overview of our results.
    $\checkmark$~polynomial time, $\times$~incompatible.}
  \label{tab:prefix-compatibility}
  \begin{tabular}{@{}lcc@{}}
    \toprule
               & Prefix-PO & Prefix-wPO \\
    \midrule
    Prefix-JR  & $\times$   & $\checkmark$ \\
    Prefix-PJR & $\times$   & \textbf{?} \\
    Prefix-EJR & $\times$   & $\times$ \\
    \bottomrule
  \end{tabular}
\end{wrapstuff}

We study whether a single ranking can guarantee both proportionality and efficiency across all committee sizes and show that even justified representation and Pareto optimality can conflict when both are required at every prefix. Note that proportional approval voting (PAV) satisfies EJR and Pareto optimality at any given committee size $k$. Hence, the difficulty lies in choosing the committees jointly, so that each is contained in the next.
Our impossibility result complements a result of \citet{JLT26a}.
They exhibit an approval election at a fixed committee size in which every JR committee admits a fractional committee that strictly improves every voter's utility. We impose prefix-PO, which compares each prefix only with integral committees of the same size. Our proof uses JR at just two committee sizes. We exploit the nested structure of the ranking to construct an integral Pareto improvement between these two sizes.

Under weak Pareto optimality, an alternative committee must make every voter strictly better off than the current committee to rule it out. When we weaken prefix-PO to prefix-wPO, we obtain a positive result. We construct an iterative rule, which we call \textsc{Minimax-Coverage}, that selects candidates based on candidate scores derived from a minimax program and additionally accounts for unrepresented voters. The rule prioritizes coverage whenever the best remaining candidate can, on average, cover more unrepresented voters per step than the previous selections did. This computes a ranking satisfying prefix-JR and prefix-wPO in polynomial time. 
In the approval-based committee election setting, \citet{Dong26a} shows that finding a committee satisfying both JR and PO is NP-hard, while \citet{PVY26a} give a polynomial-time algorithm based on local search for PAV that satisfies both EJR+, a strengthening of EJR, and wPO.

Lastly, the compatibility of prefix-JR and prefix-wPO raises the question of how much proportionality a ranking can guarantee while retaining weak Pareto optimality. We show that some approval profile admits no ranking satisfying both prefix-EJR and prefix-wPO. Whether the intermediate requirement of prefix-PJR is compatible with prefix-wPO remains open.

\section{Related work} 

\citet{SLB+17a} introduced proportional ranking, which can be viewed as the committee-monotonic extension of approval-based committee voting. 
For sequential proportional approval voting (seq-PAV), sequential Phragmén (seq-Phrag), and the $2$-geometric rule, they bound the prefix length needed to give a voter group an average of at least $\ell$ approved winners as a function of its size, provided that its members have at least $\ell$ commonly approved candidates.

Seq-PAV, reverse seq-PAV, and the $2$-geometric rule can each produce a ranking with a prefix that violates JR \citep{ABC+17a,papa2026reverse}. Seq-Phrag and the maximin support method --- the latter being introduced by \citet{SFFB24a} --- satisfy PJR+ \citep{BrPe23a}, a strengthening of PJR. Both add candidates one at a time independently of the target committee size, so their selection orders satisfy PJR+ at every prefix.

\citet{SaFi19a} show that committee monotonicity is incompatible with perfect representation. This axiom requires the rule to select only committees that admit an assignment of each voter to an approved winner and exactly $n/k$ voters to each of the $k$ winners, whenever such a committee exists. \citet{LaSk20a} show that seq-Phrag can select a Pareto-dominated committee. Our first impossibility result extends this conclusion to every committee-monotonic rule that guarantees JR.

\paragraph{Extended justified representation.} 
\citet{BrPe23a} show that for every pair of consecutive sizes $k$ and $k+1$, there exist nested committees that both satisfy EJR+. The strengthening from EJR to EJR+ is analogous to that from PJR to PJR+. 
Whether every approval profile admits a ranking satisfying prefix-EJR remains open \citep{SaFi19a, LaSk23a, CGP26a}.
In the party-approval setting, \citet{BGP+24a} obtain EJR and committee monotonicity by combining majoritarian portioning with a committee-monotonic apportionment method satisfying the lower quota.

On two restricted preference domains, the prefix-PJR guarantee of seq-Phrag extends to prefix-EJR \citep{BFJL24a}.
First, suppose that the approval ballots are \emph{laminar}, that is, any two ballots are either nested or disjoint.
Since the ballots of a cohesive group have a non-empty intersection, they are totally ordered by inclusion.
Consequently, a voter with a largest ballot in the group approves every winner counted toward the group's PJR guarantee, establishing EJR.

Second, consider the \emph{Voter Extremal Interval} domain \citep{ElLa15a}, in which the supporters of each candidate form a prefix or a suffix of a common voter order. Breaking ties in favor of candidates with more supporters ensures that seq-Phrag ranks each candidate ahead of every candidate whose set of supporters is a strict subset of its own \citep{BFJL24a}.
To see why this implies prefix-EJR, consider a cohesive group with an unelected commonly approved candidate. By the tie-breaking convention, every winner supported from the same end of the voter order is approved by the entire group. All remaining winners approved by some group member are approved by the group's voter closest to the opposite end. Thus, a single voter approves all winners counted toward the group's PJR guarantee.
Interestingly, the same tie-breaking convention also guarantees prefix-fPO on the Voter Extremal Interval domain. At every prefix, no unelected candidate's supporter set strictly contains that of an elected candidate. On the more general Voter Interval domain, this condition is sufficient for Pareto optimality \citep{Schu26a}, which coincides with fractional Pareto optimality on this domain \citep{becker2026frac}.

\paragraph{Sequential decisions and changes in the candidate set.}
The question of whether every approval profile admits a prefix-EJR ranking also arises in sequential decision-making. \citet{CGP26a} show that an online rule satisfying weak EJR for sequential decisions would yield a committee-monotonic approval rule satisfying EJR. A related impossibility concerns what happens when winners leave. \citet{OhPe26a} show that JR is incompatible with resignation monotonicity, which requires that, after the resignation of one or more winners, there exists a winning committee of the original size in the reduced election that contains all remaining winners, provided that sufficiently many candidates remain. Other work studies committee selection when candidates arrive online or when selections can depart from the ranking order \citep{DHLS22a, IsBr25a}.

\paragraph{Ranked preferences.}
With ranked preferences, committee monotonicity characterizes the best-$k$ rules, whose winning committees consist of the size-$k$ prefixes of a profile-dependent set of collective rankings \citep{EFSS17a}. The Solid Coalition Refinement rule of \citet{ALP+24a} produces rankings whose prefixes satisfy inclusion proportionality for solid coalitions (IPSC). IPSC reduces to proportionality for solid coalitions (PSC) on strict preferences and implies PJR on approval preferences. Since PJR implies JR, \Cref{thm:main} yields an approval profile on which every ranking returned by Solid Coalition Refinement has a Pareto-dominated
prefix. 
\citet{ALP+24a} also show that committee monotonicity is incompatible with Rank-JR even for strict preferences. For each rank cutoff $r$, \citet{BrPe23a} obtain an approval profile by letting voters approve all candidates of rank at most $r$, where a candidate's rank is one plus the number of candidates strictly preferred to it. Rank-JR requires the same committee to satisfy JR at every resulting approval profile.

\section{Preliminaries}\label{sec:prelim}\label{sec:model}
For $x\in\mathbb R$, write $x_+=\max\{x,0\}$, and for $x \in \mathbb N$, write $[x] = \{1, \dots, x\}$.

Let $N = [n]$ be the set of voters and $C$ the set of $m$ candidates. Each voter $i\in N$ approves a non-empty set $A_i\subseteq C$. 
We write $A=(A_i)_{i \in N}$ for an approval profile and $\mathcal A$ for the set of possible approval profiles. For a given candidate $c \in C$, let $N_c = \{i \in N \colon c \in A_i\}$ be its support.
Let $k \in [m]$ denote the committee size. The set of size-$k$ committees is given by $\Committees_k=\{W\subseteq C \colon \lvert W \rvert = k\}$. For every $W \in \Committees_k$, voter $i$ has utility $u_i(W)=|A_i\cap W|$ and is represented by $W$ if $u_i(W)>0$.

An \emph{(approval-based) committee rule} $f$ assigns to each profile $A$ and size $k$ a non-empty family $f(A,k)\subseteq\Committees_k$ of winning committees. It is called \emph{resolute} if $\lvert f(A,k) \rvert = 1$ for all $A$ and $k$.

\begin{definition}[\citet{EFSS17a}]
    A rule $f$ is \emph{committee-monotonic} (CM) if for every profile $A$ and every $1\le k<m$,
    \begin{enumerate}[label=(\textbf{CM\arabic*}), labelindent=1em, leftmargin=*]
      \item\label{cm:up} every $W\in f(A,k)$ is contained in some $W'\in f(A,k+1)$, and
      \item\label{cm:down} every $W'\in f(A,k+1)$ contains some $W\in f(A,k)$.
    \end{enumerate}
\end{definition}

In words, committee monotonicity requires us to fill seats one at a time. The order in which the candidates enter determines a ranking $\pi = (c_1, \dots, c_m) \in \Pi$, where $\Pi$ is the set of all possible linear orders over $C$.
Its size-$k$ prefix is the committee $\pi[k]=\{c_1,\dots,c_k\} \in \Committees_k$, with $\pi[0]=\emptyset$.

An \emph{approval ranking correspondence} $F\colon\mathcal A \rightrightarrows \Pi$ assigns a non-empty subset of rankings to each approval profile. 
A committee rule $f$ is committee-monotonic if and only if there is a ranking correspondence $F$ such that
\[
    f(A,k)=\{\pi[k]:\pi\in F(A)\}
\]
for all profiles $A$ and committee sizes $k$. Hence, a resolute committee-monotonic rule determines one particular linear order for a given profile $A$.
This characterization, originally established for ranked preferences by \citet{EFSS17a}, carries over verbatim to the approval setting, since their proof relies only on the inclusion relations among winning committees of consecutive sizes.

\paragraph{Efficiency.}
A committee $W\in\Committees_k$ is \emph{Pareto optimal} (PO) if there is no committee $W'\in\Committees_k$ such that $u_i(W')\ge u_i(W)$ for every voter $i\in N$, with strict inequality for at least one voter. It is \emph{weakly Pareto optimal} (wPO) if there is no committee $W'\in\Committees_k$ such that $u_i(W')>u_i(W)$ for every voter $i\in N$.

\paragraph{Proportionality.}
For $k\in[m]$ and $\ell\ge1$, a coalition $S\subseteq N$ is \emph{$\ell$-cohesive} if it has at least $\ell n/k$ voters and its members all approve at least $\ell$ common candidates, that is, $\lvert \bigcap_{i \in S}A_i \rvert \ge \ell$.
A committee $W \in \Committees_k$ of size $k$ satisfies \emph{justified representation} (JR) if every $1$-cohesive group contains a voter represented by $W$. 
For every integer $\ell\ge 1$ and every $\ell$-cohesive group $S$, \emph{proportional justified representation} (PJR) requires $\lvert W \cap \bigcup_{i\in S} A_i \rvert \ge\ell$ \citep{SFE+17a}, and \emph{extended justified representation} (EJR) requires $u_i(W) \ge \ell$ for some $i\in S$. EJR implies PJR because the candidates approved by this voter count toward the group's representation. The $\ell=1$ condition of PJR is JR.

\paragraph{Extension to rankings.}
We extend committee properties to rankings by requiring them to hold at every prefix.
Let $\Phi$ be a committee property, possibly a conjunction of several properties. An approval-based committee rule $f$ satisfies $\Phi$ if, for every profile $A$ and committee size $k\in[m]$, every committee $W\in f(A,k)$ satisfies $\Phi$.

At a given profile $A$, a ranking $\pi$ satisfies \emph{prefix-$\Phi$} if $\pi[k]$ satisfies $\Phi$ for every $k \in [m]$. A ranking correspondence $F$ satisfies prefix-$\Phi$ if, for every profile $A$, every ranking $\pi\in F(A)$ satisfies prefix-$\Phi$ at $A$.

\begin{lemma}\label{lem:chain}
    Let $\Phi$ be a committee property.
    \begin{enumerate}[label=(\roman*)]
        \item\label{chain:rule}
        If a committee rule $f$ satisfies $\Phi$ and at least one of \ref{cm:up} and \ref{cm:down}, then for every approval profile $A$ there exists a ranking $\pi$ such that $\pi[k]\in f(A,k)$ for every $k\in[m]$. In particular, $\pi$ satisfies prefix-$\Phi$ at $A$.
    
        \item\label{chain:ranking}
        If every approval profile admits a ranking satisfying prefix-$\Phi$, then there exists a resolute
        committee-monotonic rule satisfying $\Phi$. Moreover, the committee rule induced by the correspondence of all rankings satisfying prefix-$\Phi$ is committee-monotonic and satisfies $\Phi$.
    \end{enumerate}
\end{lemma}

\begin{proof}
    For \ref{chain:rule}, fix a profile $A$. If $f$ satisfies \ref{cm:up}, start with a winning committee of size $1$ and repeatedly add one candidate while maintaining a winning committee.
    If $f$ satisfies \ref{cm:down}, start with $C$ and repeatedly remove one candidate while maintaining a
    winning committee.
    Either construction yields a nested chain of winning committees, one of each size. The ranking induced by this chain satisfies prefix-$\Phi$ because every winning committee satisfies $\Phi$.
    
    For \ref{chain:ranking}, take the prefixes of one or all prefix-$\Phi$ rankings at each profile. Each ranking supplies a full chain of committees satisfying $\Phi$ and both monotonicity conditions. Taking a single ranking yields a resolute rule. 
\end{proof}

\section{Justified Representation and Pareto Optimality} \label{sec:impossibility}

We show that prefix-JR and prefix-PO are incompatible. In fact, our impossibility result holds under a substantially weaker proportionality requirement. We construct an approval profile for which every ranking satisfying JR at just two prescribed committee sizes necessarily has a Pareto-dominated prefix.
The rest of this section is devoted to proving the following theorem.

\begin{theorem}\label{thm:main}
    Prefix-JR and prefix-PO are incompatible.
\end{theorem}

We start by constructing the specific approval profile. A \emph{cell} is a set of four voters. For each voter group $g=1,\ldots,10$, take six cells and two special voters $a_g, b_g$. 
There is one extra cell $O$ outside the groups. All cells are disjoint, and the special voters are distinct and not part of any cell. The voter set $N_g$ of group $g$ and the electorate $N$ with $n=264$ voters are defined by
\[
    N_g = \{a_g, b_g\}\cup S_{g,*} \cup \bigcup_{j=0}^{4} S_{g,j}, \qquad N = O\cup\bigcup_{g=1}^{10} N_g.
\]

\begin{figure}[!ht]
    \centering
    \definecolor{localX}{HTML}{385C7D}
    \definecolor{localY}{HTML}{9C5022}
    \newcommand{\localwheel}[1]{%
        \foreach \i in {0,...,4} {
            \coordinate (P\i) at ({126-72*\i}:#1);
        }%
        \coordinate (Hub) at (0,0);
        \draw[wheel] (P0) -- (P1) -- (P2) -- (P3) -- (P4) -- cycle;%
    }
    
    \begin{tikzpicture}[
        font=\small,
        wheel/.style={draw=black!22, line width=0.45pt},
        example triangle/.style={draw=#1, fill=#1!15, line width=0.9pt},
        other triangle/.style={draw=#1!55, fill=#1!11, line width=0.55pt},
        cell/.style={
            draw=black!30, fill=white, rounded corners=1pt,
            minimum width=8mm, minimum height=5mm, inner sep=2pt
        },
        selected/.style={draw=#1, fill=#1!15, line width=0.75pt},
        small cell/.style={
            fill=white, text=black!56, rounded corners=0.6pt,
            font=\scriptsize, minimum width=2.7mm, minimum height=2.7mm,
            inner sep=0.7pt
        },
        small selected/.style={draw=#1!47, fill=#1!11, text=black!82},
        voter label/.style={
            draw=#1, fill=#1!8, rounded corners=6pt,
            inner xsep=6pt, inner ysep=3pt
        }
    ]
    \foreach \family/\kind/\voter/\tone in {0/x/a/localX,1/y/b/localY} {
        \begin{scope}[shift={({6.15*\family},0)}]
            \localwheel{1.5}
            \node[text=\tone] at (0,1.88) {$\kind_{g,0}$};
    
            \ifnum\family=0\relax
                \path[example triangle=\tone] (P0) -- (P1) -- (Hub) -- cycle;
                \node[cell,selected=\tone] at (Hub) {$S_{g,*}$};
                \def\lastringcell{-1}
            \else
                \path[example triangle=\tone] (P0) -- (P1) -- (P3) -- cycle;
                \def\lastringcell{3}
            \fi
    
            \foreach \i in {0,...,4} {
                \pgfmathtruncatemacro{\covered}{(\i==0)||(\i==1)||(\i==\lastringcell)}
                \ifnum\covered=1\relax
                    \node[cell,selected=\tone] at (P\i) {$S_{g,\i}$};
                \else
                    \node[cell] at (P\i) {$S_{g,\i}$};
                \fi
            }
            \node[voter label=\tone] at (0,-2.12) {Special voter $\voter_g$};
    
            \foreach \j in {1,...,4} {
                \begin{scope}[shift={(2.62,{1.46-1.14*(\j-1)})}]
                    \localwheel{0.46}
                    \node[anchor=west, font=\footnotesize, text=black!76] at (0.62,0)
                        {$\kind_{g,\j}$};
                    \pgfmathtruncatemacro{\nextcell}{mod(\j+1,5)}
    
                    \ifnum\family=0\relax
                        \path[other triangle=\tone]
                            (P\j) -- (P\nextcell) -- (Hub) -- cycle;
                        \node[small cell,small selected=\tone] at (Hub) {$S_{g,*}$};
                        \def\lastringcell{-1}
                    \else
                        \pgfmathtruncatemacro{\lastringcell}{mod(\j+3,5)}
                        \path[other triangle=\tone]
                            (P\j) -- (P\nextcell) -- (P\lastringcell) -- cycle;
                    \fi
    
                    \foreach \i in {0,...,4} {
                        \pgfmathtruncatemacro{\covered}{%
                            (\i==\j)||(\i==\nextcell)||(\i==\lastringcell)}
                        \ifnum\covered=1\relax
                            \node[small cell,small selected=\tone] at (P\i) {$\i$};
                        \else
                            \node[small cell] at (P\i) {$\i$};
                        \fi
                    }
                \end{scope}
            }
        \end{scope}
    }
    \end{tikzpicture}
    \caption{Visualization of the approval structure of the \emph{local} candidates for group $g$. Each shaded triangle connects the three cells covered by a single candidate.}
    \label{fig:local}
\end{figure}
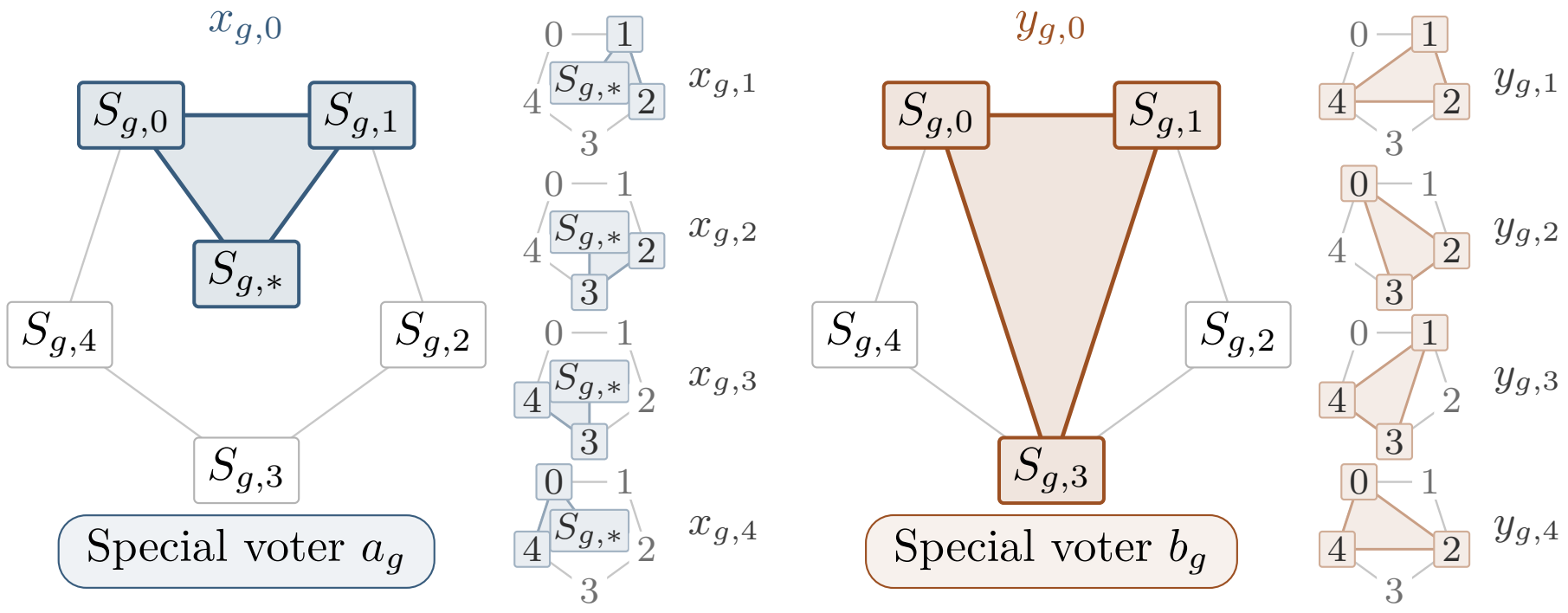

In the following, second indices are read modulo $5$. A candidate $c$ covers a cell $S$ if $S\subseteq N_c$. Group $g$ has $10$ \emph{local candidates} $x_{g,j},y_{g,j}$ for $j=0,\ldots,4$ with the following supporters:
\[
    \begin{aligned}
    N_{x_{g,j}} &= \{a_g\}\cup S_{g,*} \cup S_{g,j}\cup S_{g,j+1},\\
    N_{y_{g,j}} &= \{b_g\}\cup S_{g,j}\cup S_{g,j+1}\cup S_{g,j+3}.
    \end{aligned}
\]
Thus, each local candidate is approved by the voters in three cells and by one special voter of its group. \Cref{fig:local} gives a visualization of the approval structure. We can observe that any two local candidates of the same group always cover a common cell. 

Let $\mathcal K=\{O\}\cup\bigcup_{g=1}^{10} \{S_{g,*},S_{g,0},\ldots,S_{g,4}\}$ be the set of all $61$ cells. For each $D \in \binom{\mathcal K}{3}$ introduce $243$ global candidates $z_{D,1},\ldots,z_{D,243}$ with
\[
    N_{z_{D,\ell}}=\bigcup_{S\in D}S \qquad\text{for }\ell=1,\ldots,243.
\]
All these candidates form the set $Z$ of \emph{global candidates}. 
Note that our construction is related to the local and cross-group candidates of \citet{JLT26a} and the triple construction of \citet{Dong26a}. 
We first establish two properties of our profile that we will need in the proof of \Cref{thm:main}.
The first claim gives a local-exchange property. We can replace one local candidate by three and increase each group member’s utility by exactly one.

\begin{claim}\label{lem:gadget}
    For each local candidate $d$ of group $g$, there is a set of three local candidates $C_d$ of $g$ such that
    $u_i(C_d) > u_i(\{d\})$ for every $i\in N_g$.
\end{claim}

\begin{proof}
    With second indices read modulo five, choose $C_d$ as follows:
    \[
    \begin{array}{ccc}
    d & C_d & \text{Cells covered twice by } C_d \\ \hline
    x_{g,j} & \{x_{g,j-1},x_{g,j+1},y_{g,j}\}
            & S_{g,*},S_{g,j},S_{g,j+1} \\
    y_{g,j} & \{y_{g,j+2},y_{g,j+3},x_{g,j}\}
            & S_{g,j},S_{g,j+1},S_{g,j+3}
    \end{array}
    \]
    In each row, $C_d$ covers the three cells of $d$ twice and the other three cells of group $g$ once. The special voter who approves $d$ approves two candidates in $C_d$, and the other special voter approves one. Hence, $u_i(C_d)=1+ u_i(\{d\}) > u_i(\{d\})$ for every $i\in N_g$.
\end{proof}

Later, we replace the global winners in the committee with one fewer
global candidate. The second claim groups the required cell coverages
into triples. For each triple, we select a global candidate that
covers exactly those three cells.

\begin{claim}\label{lem:packing}
    Let $h$ be a positive integer. If a list of $3h$ cells contains at most $h$ copies of each cell, it can be partitioned into $h$ triples of distinct cells. 
\end{claim}

\begin{proof}
    Order the list so that copies of the same cell are consecutive.
    Deal the entries into $h$ piles in a cyclic order. Each pile receives three entries. Since each cell appears in a block of at most $h$ consecutive entries, its copies are distributed to different piles.
\end{proof}

\begin{proof}[Proof of \Cref{thm:main}]
    We now fix a ranking satisfying JR at committee sizes $22$ and $n$, and let $W_k$ denote its size-$k$ prefix.
    We show that $W_t$ is Pareto-dominated for some $22<t\le n$. 

    First, observe that at most two cells are uncovered by $W_{22}$. Otherwise, the $n/22=12$ voters in the three uncovered cells would form an unrepresented group that jointly approves a global candidate, contradicting JR.
    Hence, $W_{22}$ covers at least $59$ distinct cells. Since each of its $22$ candidates covers exactly three cells, at most $66-59=7$ cells are covered more than once. Consequently, at most $9$ cells are either uncovered or covered more than once. Since in total there are $10$ groups, there exists a group $g$ such that each of its six cells is covered exactly once.
    
    Since any two local candidates of group $g$ cover a common cell, $W_{22}$ contains at most one local candidate of $g$. At committee size $n$, each voter forms a $1$-cohesive group on its own, and thus, JR requires every voter to be represented. In particular, $W_n$ must contain at least two local candidates of group $g$, since $a_g$ and $b_g$ approve disjoint sets of local candidates and no global candidates.

    Now let $t$ be the smallest index such that $W_t$ contains two local candidates of group $g$, and denote these by $c$ and $d$ in order of arrival. By construction, $22 < t \le n$.
    Consider the committee $W'=(W_t\setminus\{c,d\})\cup C_d$, where $C_d$ is given by \Cref{lem:gadget}.
    Since $c$ and $d$ are the only local candidates of group $g$ in $W_t$, it holds that $(W_t \setminus \{c,d\}) \cap C_d = \emptyset$, and therefore, we have $\lvert W' \rvert =t+1$.
    Moreover, for every voter $i\in N_g$,
    \[
        u_i(W') - u_i(W_t) = u_i(C_d) - u_i(\{c,d\}) = 1 - u_i(\{c\}),
    \]
    while the utility of every voter outside $N_g$ remains unchanged.
    
    Let $D$ be the set of three cells of group $g$ missed by $c$. The local exchange increases the utility of every voter in $\bigcup_{S\in D}S$ and of the special voter who does not approve $c$ by exactly one. It therefore suffices to replace the global winners by one fewer global candidate in a way that decreases the utility of each voter in $\bigcup_{S\in D}S$ by one and leaves all other utilities unchanged.
    
    Let $P_k=W_k\cap Z$ be the set of global winners at size $k$ and write $p=\lvert P_{22}\rvert$. In each group, the first local winner covers three cells, and each subsequent local winner adds at most two. Hence, the local winners of $W_{22}$ cover at most $2(22-p)+10$ distinct cells. Since each global winner covers three cells, we obtain $59 \le 2 (22-p)+ 10+ 3p = 54+p$, and thus $p \ge 5$.
    
    Moreover, if all global winners in $P_{22}$ covered a common cell, they would cover at most $1+2p$ distinct cells.
    Consequently, $W_{22}$ would cover at most $2(22-p)+10+1+2p=55$ distinct cells, a contradiction. Hence, every cell is missed by at least one global winner in $P_{22}$.
    
    Since $D$ contains only cells of $g$, we know that each cell in $D$ is covered exactly once by $W_{22}$. Since $c$ is the only possible local winner of group $g$
    in $W_{22}$ and misses every cell in $D$, these cells must be covered by global winners.
    Set $h=|P_t|-1$. Since $P_{22}\subseteq P_t$, we have $h\ge p-1\ge4$.
    For each cell $S\in\mathcal K$, set
    \[
        \lambda_S=\bigl|\{z\in P_t:S\subseteq N_z\}\bigr|-\mathbf{1}[S\in D].
    \]
    The three cells in $D$ are covered by candidates in $P_{22}\subseteq P_t$, so $\lambda_S\geq0$. Every cell is missed by at least one candidate in $P_{22}$, so $\lambda_S\leq |P_t|-1=h$. Each candidate in $P_t$ covers three cells, and we subtract one from the count of each of the three cells in $D$. Hence, $\sum_{S\in\mathcal K}\lambda_S=3|P_t| - 3 = 3h$.
    
    By \Cref{lem:packing}, $h$ triples realize the target counts.
    The twenty special voters require twenty distinct local winners in $W_n$, so $|P_t|\leq n-20= 244$ and $h\leq 243$. The packing therefore uses any one triple at most $243$ times. Replace the $|P_t|$ global winners of $W_t$ with $h=|P_t|-1$ global candidates. For each triple in the packing, select one candidate that covers exactly those three cells. If a triple occurs more than once, use a different copy for each occurrence. All $243$ copies of each triple are available at this step.
    The global exchange frees one seat and removes one approval from each voter in the cells of $D$. The local exchange restores these approvals and strictly improves a special voter's utility. The resulting size-$t$ committee therefore Pareto-dominates $W_t$.
\end{proof}

Combining the impossibility theorem with \Cref{lem:chain} yields the following result for committee election rules.

\begin{corollary}\label{cor:main}
    No approval-based committee rule satisfies JR, Pareto optimality, and committee monotonicity. This impossibility holds even if committee monotonicity is weakened to either \ref{cm:up} or \ref{cm:down}.
\end{corollary}

\section{Justified Representation and Weak Pareto Optimality} \label{sec:wpo}

While prefix-JR and prefix-PO are incompatible, every approval profile admits a ranking satisfying prefix-JR and prefix-wPO. We introduce \textsc{Minimax-Coverage}, a ranking rule that computes such a ranking
in polynomial time.
At each step, the algorithm either selects a candidate who represents the most currently unrepresented voters or selects one with the highest weighted approval score computed by a minimax program. In this section, we prove the following statement.

\begin{theorem}\label{thm:wpo}
    \textsc{Minimax-Coverage} satisfies prefix-JR and prefix-wPO. 
\end{theorem}

Let $w\in\Delta^n$ be a vector of welfare weights, with one weight $w_i$ for each voter $i\in N$. Here, $\Delta^n$ is the $(n-1)$-dimensional unit simplex, so the weights are non-negative and sum to one. For each candidate $c\in C$, its weighted approval score
$s_w(c)=\sum_{i\in N:\,c\in A_i}w_i$ is the total welfare weight of
its supporters. We choose the weights $w$ to minimize the highest
candidate score by solving
\begin{equation*} \tag{Minimax Program} \label{lp:wpo-weights}
    \begin{aligned}
    \min\quad & b\\
    \text{s.t.}\quad
    & s_w(c) \leq b \quad\text{for all  } c\in C,\\
    & w \in \Delta^n, \quad b\in \mathbb R. 
    \end{aligned}
\end{equation*}
Let $(w^*, b^*)$ be an optimal solution to the program. 
By $W_j=\{c_1,\ldots,c_j\}$, we denote the committee selected so far and write $N^-_j=\{i\in N:A_i\cap W_j=\emptyset\}$ for the voters who remain unrepresented before the algorithm selects $c_{j+1}$. Finally,
\[
    r_j = 1-\frac{|N^-_j|}{n},
    \qquad 
    t_j = \max_{c\in C\setminus W_j}\frac{|N_c\cap N^-_j|}{n}
\]
denote the fraction of represented voters and the maximal coverage that an unelected candidate can provide to uncovered voters, respectively. We use the convention $t_m=0$. 

\textsc{Minimax-Coverage} makes a \emph{coverage step} exactly when $j \cdot t_j>r_j$. For $j\geq 1$, this means that the best remaining
candidate would newly represent more voters than the average number
newly represented per step so far.
The minimax program minimizes the largest candidate score, which bounds the loss in a coverage step. This is used to show that our algorithm satisfies prefix-wPO. At the minimax optimum, the dual program further guarantees that a \emph{score step} covers at least a $b^*$-fraction of the remaining unrepresented voters when ties are broken by coverage.

\begin{algorithm}[!ht]
    \caption{\textsc{Minimax-Coverage}}
    \label{alg:wPO_rule}
    \begin{algorithmic}[1]
    \Require Approval profile $A$
    \Ensure Ranking $\pi=(c_1,\ldots,c_m)$
    \State Solve the \ref{lp:wpo-weights} to obtain optimal voter weights $w^*$
    \State Compute $s_{w^*}(c)$ for each $c\in C$
    \State $W_0\gets\emptyset$ and $N^-_0\gets N$
    \For{$j=0,\ldots,m-1$}
        \State $g(c)\gets |N_c\cap N^-_j|$ for each $c\in C\setminus W_j$
        \State $r_j\gets 1-|N^-_j|/n$
        \State $t_j\gets \max_{c\in C\setminus W_j}g(c)/n$
        \If{$j \cdot t_j>r_j$}
            \State $c_{j+1}\in \arg\max_{c\in C\setminus W_j}g(c)$ \Comment{Coverage step}
        \Else
            \State $c_{j+1}\in \arg\max_{c\in C\setminus W_j} (s_{w^*}(c),g(c))$ lexicographically \Comment{Score step}
        \EndIf
        \State $W_{j+1}\gets W_j\cup\{c_{j+1}\}$ and
               $N^-_{j+1}\gets N^-_j\setminus N_{c_{j+1}}$
    \EndFor
    \State \Return $\pi=(c_1,\ldots,c_m)$
    \end{algorithmic}
\end{algorithm}

\begin{lemma} \label{lem:score-step}
    In every score step, $|N^-_{j+1}|\le (1-b^*)|N^-_j|$.
\end{lemma}

\begin{proof}
    Let $q \in \Delta^m$ be a distribution over the candidates.
    The dual of the \ref{lp:wpo-weights} is then given by
    \begin{equation*}\tag{Maximin Dual}\label{lp:wpo-dual}
        \begin{aligned}
        \max \quad & \beta\\
        \text{s.t.} \quad
        & \sum_{c\in A_i}q_c\ge \beta \quad \text{for all }i\in N,\\
        & q \in \Delta^m, \quad \beta\in\mathbb R.
        \end{aligned}
    \end{equation*}
    Fix an optimal dual solution $(q^*,\beta^*)$. By strong
    duality, $\beta^*=b^*$, so
    \[
        b^* \le \sum_{i\in N} w_i^* \sum_{c\in A_i}q_c^* = \sum_{c\in C} q_c^* s_{w^*}(c) \le b^*.
    \]
    Since every score is at most $b^*$, every candidate with $q_c^*>0$ has score $b^*$.
    Summing the dual constraints over the unrepresented voters gives
    \[
        \sum_{c\in C} q_c^* |N_c \cap N^-_j| = \sum_{i\in N^-_j}\sum_{c\in A_i}q_c^* \ge b^* |N^-_j|.
    \]
    Thus, some candidate with score $b^*$ is approved by at least $b^*|N^-_j|$ voters in $N^-_j$. If $N^-_j=\emptyset$, the claim holds immediately. Otherwise, this candidate has an approver in $N^-_j$, since $b^*\ge 1/m > 0$ by dual feasibility of the uniform distribution. Hence, it is unelected.
    The score step breaks ties by new coverage, so it represents at least $b^*|N^-_j|$ new voters. This leaves at most $(1-b^*)\lvert N^-_j\rvert$ voters unrepresented.
\end{proof}

We now use this lemma to show that our algorithm iteratively builds a ranking for which each committee satisfies justified representation and weak Pareto optimality.

\begin{proposition}\label{prop:prefix-jr}
    \textsc{Minimax-Coverage} satisfies prefix-JR.
\end{proposition}

\begin{proof}
    We start by showing via induction that $r_j > (j-1)t_j$. This holds at $j=0$ because $t_0>0$.
    In a coverage step, the induction hypothesis gives $r_{j+1}= r_j + t_j > j \cdot t_j$. In a score step with $r_j<1$, \Cref{lem:score-step} gives $|N^-_{j+1}|\le (1 - b^*)|N^-_j| < |N^-_j|$, since $b^* > 0$. Thus, $r_{j+1} > r_j\ge j \cdot t_j$, where the second inequality follows because we are in a score step. In both cases, $t_{j+1}\le t_j$ gives $r_{j+1}>j \cdot t_{j+1}$. If $r_j=1$, this holds because $r_{j+1}=1$ and $t_{j+1}=0$.

    Since $r_j+t_j\le 1$, the induction bound gives $j \cdot t_j < 1$. A JR violation at size $j \ge 1$ would leave at least $n/j$ unrepresented voters who approve a common candidate. That candidate would give $t_j \ge \frac{n/j}{n} = 1/j$, a contradiction.
\end{proof}

To prove prefix-wPO, we first bound the cumulative loss in weighted approval score incurred by coverage steps.

\begin{lemma}\label{lem:wpo-score-loss}
    Let $e_k$ be the number of score steps among the first $k$ selections. For every $T \in \Committees_k$,
    \begin{equation}\label{eq:wpo-score-loss}
        \sum_{c\in T}s_{w^*}(c)-\sum_{c\in W_k}s_{w^*}(c)
        \le b^*(k-e_k)
        \le b^*\max\{0,\lceil 1/b^*\rceil-2\}.
    \end{equation}
\end{lemma}

\begin{proof}
    Write $G_j=(1/b^*+e_j-1)r_j$. We prove by induction that $G_j\ge j$ for every $j$, with strict inequality if any of the first $j$ selections was a coverage step. For $j=0$, we have $r_0=0$, so $G_0=0$. Now suppose the claim holds at $j$ and consider selection $j+1$.
    In a \emph{score step}, $e_{j+1}=e_j+1$, and \Cref{lem:score-step} gives $r_{j+1}-r_j\ge b^*(1-r_j)$. Hence,
    \[
        \begin{aligned}
        G_{j+1}-G_j
        & =r_j+(1/b^*+e_j)(r_{j+1}-r_j)\\
        & \ge r_j+(1/b^*+e_j)b^*(1-r_j)\\
        & \ge r_j+(1-r_j)=1.
        \end{aligned}
    \]
    Thus, $G_{j+1}\ge G_j+1\ge j+1$, with strict inequality if $G_j>j$.
    In a \emph{coverage step}, $e_{j+1}=e_j$ and $r_{j+1}=r_j+t_j$. The first selection is a score step, so
    $j\ge1$ and $e_j\ge1$. The coverage condition $jt_j>r_j$ implies $r_{j+1}>(1+1/j)r_j$. Multiplying by the positive coefficient $1/b^* + e_j-1$ gives $ G_{j+1}>(1+1/j)G_j\ge (1+1/j)j=j+1$.
    This completes the induction.

    For the first inequality, list the committee $T=\{d_1,\ldots,d_k\}$ in non-increasing order of weighted score. At selection $j$, at least one of $d_1,\ldots,d_j$ remains available because only $j-1$ candidates have been selected. In a score step, the algorithm therefore chooses a candidate $c_j$ with $s_{w^*}(c_j)\ge s_{w^*}(d_j)$. In a coverage step, $s_{w^*}(d_j)-s_{w^*}(c_j)\le b^*$ because all scores lie in
    $[0,b^*]$. Summing over the $k$ selections, of which $k-e_k$ are coverage steps, gives
    \[
        \sum_{j=1}^k\bigl(s_{w^*}(d_j)-s_{w^*}(c_j)\bigr) \le b^*(k-e_k).
    \]
    If a coverage step has occurred by size $k$, then $r_k\le1$ gives $k<G_k\le 1/b^*+e_k-1$, and hence, $k-e_k<1/b^*-1$. Since $k-e_k$ is an integer, it is at most $\lceil 1/b^*\rceil-2$. If no coverage step has occurred, then $k-e_k=0$. In both cases,
    \[
        b^*(k-e_k)\le b^*\max\{0,\lceil 1/b^*\rceil-2\},
    \]
    which proves the second inequality in \Cref{eq:wpo-score-loss}.
\end{proof}

\begin{proposition}\label{prop:prefix-wpo}
    \textsc{Minimax-Coverage} satisfies prefix-wPO.
\end{proposition}

\begin{proof}
    Fix $k$ and suppose that a size-$k$ committee $T$ strictly improves every voter's utility relative to $W_k$. Utilities are integers, so $u_i(T)-u_i(W_k)\ge1$ for every $i\in N$. By the definition of $s_{w^*}$, the weighted-score gain is
    \[
        \sum_{c\in T}s_{w^*}(c)-\sum_{c\in W_k}s_{w^*}(c)
        =\sum_{i\in N}w_i^*\bigl(u_i(T)-u_i(W_k)\bigr)
        \ge \sum_{i\in N}w_i^*=1.
    \]

    Combining the gain of at least one with the upper bound from \Cref{lem:wpo-score-loss} gives
    \[
        1 \le b^*\max\{0,\lceil 1/b^*\rceil-2\} \le b^*\max\{0,(1/b^*+1)-2\} = b^*(1/b^*-1)=1-b^*<1.
    \]
    This contradiction therefore rules out a strict Pareto domination at every prefix.
\end{proof}

Together, \Cref{prop:prefix-jr,prop:prefix-wpo} prove \Cref{thm:wpo} for every optimal weight vector $w^*$ and every resolution of ties left by our two selection criteria. For a polynomial-time implementation on an explicit approval profile, solve the rational linear program once for an exact optimum of polynomial encoding length. This takes polynomial time by rational linear programming. The scores and coverage comparisons can then be computed exactly in polynomial time.

\paragraph{Fractional Pareto optimality.}
A fractional committee of size $k$ is a vector $x\in[0,1]^C$ with $\sum_{c\in C}x_c=k$. Voter $i$ derives utility $u_i(x)=\sum_{c\in A_i}x_c$ from $x$.
A size-$k$ committee satisfies \emph{fractional Pareto optimality (fPO)} if no fractional committee of the same size gives every voter at least as much utility and some voter strictly more. It satisfies \emph{weak fractional Pareto optimality (wfPO)} if no fractional committee of the same size gives every voter strictly more utility.

At some approval profile and fixed committee size, no integral committee satisfies both JR and wfPO \citep{JLT26a}.
We use the weighted-score bound from the proof of \Cref{prop:prefix-wpo} to obtain an additive approximation to wfPO.
For $\varepsilon\ge 0$, a committee $W$ satisfies \emph{$\varepsilon$-additive wfPO} if every fractional committee $x$ of the same size satisfies
\[
    \min_{i\in N}\bigl(u_i(x)-u_i(W)\bigr)\le\varepsilon.
\]

\begin{corollary}\label{cor:approx-wfpo}
    Every prefix of the ranking returned by \Cref{alg:wPO_rule} satisfies $\varepsilon$-additive wfPO for
    \[
        \varepsilon=b^*\max\{0,\lceil 1/b^*\rceil-2\}.
    \]
    In particular, if $b^*\ge 1/2$, every prefix satisfies wfPO.
\end{corollary}

\begin{proof}
    Let $x$ be a fractional committee of size $k$, and let $T$ consist of the $k$ candidates with the highest weighted approval scores. Since $0\le x_c\le1$ and $\sum_{c\in C}x_c=k$, the weighted score of $x$ is at most that of $T$. Hence, the second bound in \Cref{lem:wpo-score-loss} gives
    \[
        \begin{aligned}
        \min_{i\in N}\bigl(u_i(x)-u_i(W_k)\bigr)
        \le \sum_{i\in N}w_i^*\bigl(u_i(x)-u_i(W_k)\bigr)
        \le \sum_{c\in T}s_{w^*}(c)-\sum_{c\in W_k}s_{w^*}(c)
        \le \varepsilon.
        \end{aligned}
    \]
    If $b^*\ge1/2$, then $\varepsilon=0$.
\end{proof}

\paragraph{Comparison to sequential Phragmén.}
Sequential Phragmén is a natural candidate for achieving both prefix-JR and prefix-wPO as it satisfies the stronger representation requirement prefix-PJR \citep{BFJL24a}.
The rule starts with an empty committee and sets $\lambda_i^{(0)}=0$ for every voter $i$, where $\lambda_i^{(j)}$ denotes voter $i$'s cumulative load after round $j$. Each selected candidate adds one unit of load, distributed among its supporters. In round $j$, for each unelected candidate $c$ with at least one supporter, the rule computes
\[
    s_c^{(j)} = \frac{1+\sum_{i\in N_c}\lambda_i^{(j-1)}}{|N_c|}.
\]
This is the common load the supporters of $c$ would reach if the additional unit were used to equalize their loads. The rule selects a candidate $c_j$ minimizing $s_c^{(j)}$ and sets
\[
    \lambda_i^{(j)} =
    \begin{cases}
        s_{c_j}^{(j)}, & i\in N_{c_j},\\
        \lambda_i^{(j-1)}, & i\notin N_{c_j}.
    \end{cases}
\]
If all remaining candidates have empty support, append them in any order and stop.
\citet{LaSk20a} show that sequential Phragmén can violate Pareto optimality. We show that it also fails weak Pareto optimality, regardless of tie-breaking. For every integer $d\geq 1$, we construct an approval profile and a committee size at which every sequential Phragmén outcome admits a same-size alternative that gives each voter $d$ more approved winners. For $d=1$, the construction uses $20$ voters and $22$ seats. This rules out using the ordinary seq-Phrag rule to combine prefix-PJR with prefix-wPO.

\begin{proposition}
    For every integer $d\geq 1$, there exist an approval profile $A$ and committee size $k$ such that, for every committee $W$ returned by seq-Phrag, there exists a committee $W' \in \Committees_k$ of the same size satisfying
    \[
        u_i(W')\geq u_i(W)+d \qquad\text{for every }i\in N.
    \]
\end{proposition}

\begin{proof}
    Fix $d\geq 1$ and set $k=20d+2$. Arrange the voters in a $5\times4$ grid with rows $R_1,\ldots,R_5$ and columns $C_1,\ldots,C_4$. The starters $s_{12}$ and $s_{23}$ have supports $R_1\cup R_2$ and $R_2\cup R_3$, respectively. Introduce $4d$ candidates supported by exactly the voters in that row and $5d$ candidates supported by exactly the voters in that column (see \Cref{fig:seq-phrag-grid}).

    \begin{figure}[htbp]
        \centering
        \definecolor{gridBlue}{HTML}{385C7D}
        \definecolor{gridOrange}{HTML}{9C5022}
        \begin{tikzpicture}[
            x=5mm, y=5mm, font=\small,
            index/.style={font=\scriptsize}
        ]
            \foreach \xshift/\heading/\multiplicity/\xmin/\ymax/\xmax/\ymin/\shadecolor in {
                0/{Starter $s_{12}$}/{One candidate}/0/0/4/-2/gridBlue,
                7.2/{Starter $s_{23}$}/{One candidate}/0/-1/4/-3/gridBlue,
                14.4/{Row candidate}/{$4d$ per row}/0/-3/4/-4/gridBlue,
                21.6/{Column candidate}/{$5d$ per column}/1/0/2/-5/gridOrange%
            } {
                \begin{scope}[shift={(\xshift,0)}]
                    \node at (2,1.3) {\heading};
                    \fill[\shadecolor!15]
                        (\xmin,\ymax) rectangle (\xmax,\ymin);
                    \draw[step=5mm, draw=black!30] (0,-5) grid (4,0);
                    \draw[\shadecolor]
                        (\xmin,\ymax) rectangle (\xmax,\ymin);

                    \foreach \col in {1,...,4}
                        \node[index] at ({\col-.5},.38) {$C_{\col}$};
                    \foreach \row in {1,...,5}
                        \node[index,anchor=east]
                            at (0,{.5-\row}) {$R_{\row}$};
                    \node at (2,-5.7) {\multiplicity};
                \end{scope}
            }
        \end{tikzpicture}
        \caption{Approval profile visualization in the sequential Phragmén construction.
        Each square represents one voter. Shading marks the supporters of the candidate shown. The last two panels illustrate the supports $R_4$ and $C_2$.}
        \label{fig:seq-phrag-grid}
    \end{figure}
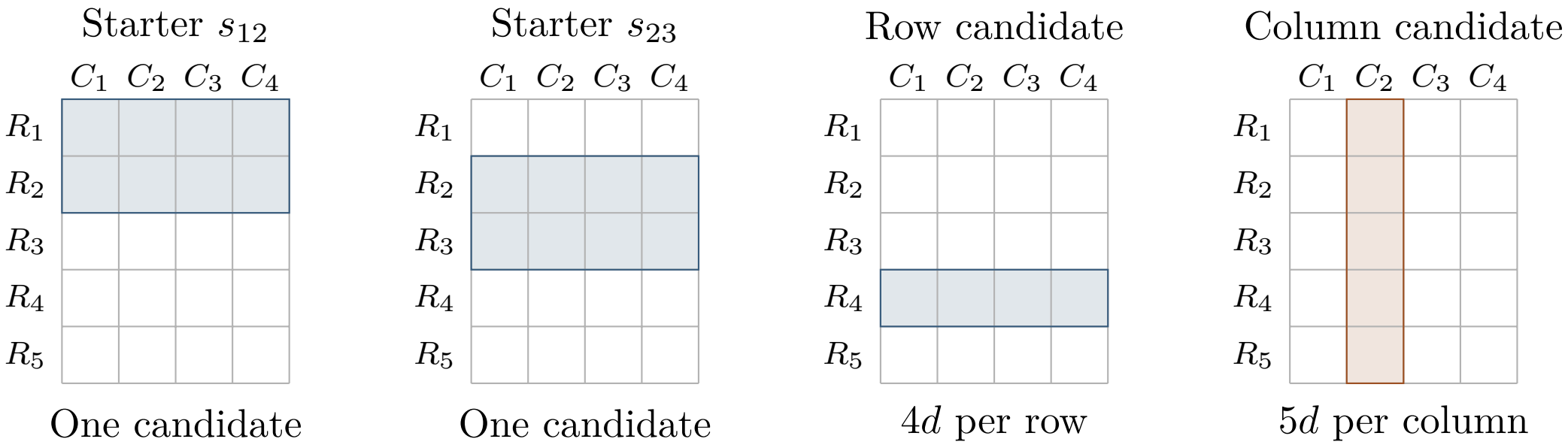

    Scale all loads by $4$. The starters have the largest supports,
    so by symmetry we may assume that $s_{12}$ wins first, giving
    each of its supporters load $1/2$. Then $s_{23}$ wins with load $(4+4\cdot(1/2))/8 = 3/4$, while every row and
    column candidate has load at least $1$. The per-voter loads in the five rows are now $(1/2, 3/4, 3/4, 0, 0)$.

    If $L_i$ is the per-voter load in row $R_i$, a row candidate
    has load $L_i+1$, while each column candidate has load $(4+\sum_i L_i)/5$. The next five row selections
    have loads $1, 1, 3/2, 7/4, 7/4$ in that order. Each is
    below the corresponding column load $6/5, 7/5, 8/5, 9/5, 2$,
    which rises by $1/5$ after each row selection. Thus each row
    wins once, raising its load by $1$. The same comparisons then repeat, so seq-Phrag selects both starters and all $20d$ row candidates, regardless of tie-breaking.

    Keep both starters and replace the $20d$ row candidates with the $20d$ column candidates. Every voter lies in one row and one column, so each loses $4d$ approved candidates and gains $5d$. Thus, $u_i(W')-u_i(W)=d$ for every voter $i$.
\end{proof}

\section{Extended Justified Representation and Weak Pareto Optimality} \label{sec:ejr}

We finally show that the methods from \Cref{sec:wpo} do not extend when strengthening prefix-JR to prefix-EJR. Similarly to \Cref{sec:impossibility}, our impossibility result requires EJR only at a prescribed sequence of committee sizes and wPO only at the largest of these sizes.
The rest of the section is devoted to proving the following statement.

\begin{theorem}\label{thm:ejr}
    There is an approval profile for which no ranking satisfies prefix-EJR and prefix-wPO.
\end{theorem}

We first bound the expected positive deviation from the mean when counting how many entries of a list occur in a random sample. The proof of \Cref{thm:ejr} applies this bound to a random voter's approvals within a block of the ranking.

For positive integers $s,h,\ell$, let $P=[sh]$ be the set of
available labels. Fix a list $(p_1,\ldots,p_{s\ell})$ of labels
from $P$, allowing repetitions. Draw $R$ uniformly from
$\binom{P}{h}$ and define the random variable
\[
    X=\bigl|\{j\in[s\ell]:p_j\in R\}\bigr|.
\]
This counts positions, so if a label occurs twice in the list
and belongs to $R$, both occurrences contribute to $X$.
For each list position $j$, the probability that $p_j$ belongs
to $R$ is $h/(sh)=1/s$. Hence, $\E X=\ell$ by linearity of
expectation.

\begin{lemma}\label{lem:ejr-excess}
    Fix an integer $\ell\ge1$. For all sufficiently large $s$
    and $h$, every list of $s\ell$ labels from $P$ satisfies
    $\E[\pos{X-\ell}]\ge\sqrt{\ell}/3$.
\end{lemma}

\begin{proof}
    We first show that the expected excess is minimized when all labels in the list are distinct. Assume $h\ge\ell$, so $|P|=sh\ge s\ell$. If a label $i$ occurs $a\ge2$ times, some label $i'$ is absent. Replace one occurrence of $i$ by $i'$ and use the same sample $R$ to compare the two counts.

    Condition on $R\setminus\{i,i'\}$ and let $c$ be its contribution to the count. The replacement leaves the count unchanged if $R$ contains both labels or neither. If $R$ contains exactly one, either choice is equally likely. The replacement changes the two possible counts from $c+a$ and $c$ to $c+a-1$ and $c+1$.
    For $g(x)=(x-\ell)_+$, the increment $g(x+1)-g(x)$ is non-decreasing. Hence,
    \[
        g(c+a)-g(c+a-1)\ge g(c+1)-g(c),
    \]
    so the replacement cannot increase the expected excess. Repeating this step makes all labels distinct. By symmetry of the uniform sample, the resulting count has the same distribution as $Z=|R\cap[s\ell]|$. Therefore, $\E[\pos{X-\ell}] \ge \E[\pos{Z-\ell}]$ for every list.

    Each label belongs to $R$ with probability $1/s$, so $\E Z=\ell$. The expected excess thus equals the expected shortfall:
    \[
        \E[\pos{Z-\ell}]
        =\E[\pos{\ell-Z}]
        =\sum_{k=0}^{\ell-1}(\ell-k)\Prb(Z=k).
    \]
    To evaluate the limit of this finite sum, fix $k<\ell$. Expanding the hypergeometric probability gives
    \begin{align*}
        \Prb(Z=k)
        =\frac{\binom{s\ell}{k}\binom{sh-s\ell}{h-k}}
                 {\binom{sh}{h}}
        \;=\; \frac{1}{k!}
          \prod_{j=0}^{k-1}\frac{(h-j)(s\ell-j)}{sh-j}
          \prod_{j=0}^{h-k-1}
          \left(1-\frac{s\ell-k}{sh-k-j}\right).
    \end{align*}
    As $s$ and $h$ both tend to infinity, each factor in the first product tends to $\ell$, as is seen by dividing its numerator and denominator by $sh$. In the second product, let $x_j=(s\ell-k)/(sh-k-j)$. Since $0\le(k+j)/(sh)<1/s$,
    \[
        h x_j=\frac{\ell-k/s}{1-(k+j)/(sh)} \longrightarrow \ell
    \]
    uniformly over $0\le j<h-k$. Thus, $\sum_j x_j\to\ell$ and $\sum_j x_j^2=O(1/h)$. Since $x_j\to0$ uniformly in $j$, the Taylor expansion $\log(1-x)=-x+O(x^2)$ as $x\to0$ gives
    \[
        \sum_j\log(1-x_j) =-\sum_j x_j+O\left(\sum_j x_j^2\right) \longrightarrow -\ell.
    \] 
    Consequently, $\Prb(Z=k)\to q_k$, where $q_k = e^{-\ell}\ell^k/k!$ for every integer $k \ge 0$. Taking limits in the finite sum and using the identity $kq_k=\ell q_{k-1}$, with $q_{-1}=0$, gives
    \[
        \E[\pos{Z-\ell}] \longrightarrow \ell\sum_{k=0}^{\ell-1}(q_k - q_{k-1}) = \ell q_{\ell-1} = \ell q_\ell.
    \]
    To bound this limit, we use the concavity of $\log$. On each unit interval, the integral of $\log$ is at least the average of its endpoint values. Summing over the unit intervals from $1$ to $\ell$ therefore gives
    \[
        \log(\ell!) - \tfrac12\log\ell \le \int_1^\ell \log x\,dx = \ell\log\ell-\ell+1.
    \]
    Exponentiating and rearranging gives $\ell!\le e\sqrt{\ell}(\ell/e)^\ell$. Therefore,
    \[
        \ell q_\ell =\frac{\ell e^{-\ell}\ell^\ell}{\ell!} \ge \frac{\sqrt{\ell}}{e}
        > \frac{\sqrt{\ell}}{3}.
    \]
    Since the joint limit is strictly above $\sqrt{\ell}/3$, the bound holds for all sufficiently large $s$ and $h$. The comparison with $Z$ makes the same threshold valid for every list.
\end{proof}

We now construct the approval profile.
Intuitively, we use two types of candidates. \emph{Flexible candidates} can represent any group of a prescribed size within one half of the electorate, while \emph{efficient candidates} have larger support, each consisting of a prescribed base support and a set of additional supporters.
We show that EJR forces many flexible candidates into a specific prefix, while it is possible to construct a committee  that strictly improves every voter's utility using the efficient candidates.

Take $r$ to be a sufficiently large multiple of $72\cdot 2^{89}$ and set $T = r\, 2^{89}$. We examine the prefixes at sizes
\[
    k_1=T^2, \qquad k_t = t\,k_1\quad(1\le t\le T),\qquad K=k_T.
\]
Thus, $k_1$ is both the first size we examine and the gap between consecutive examined sizes, also referred to as the step size. 

We split the electorate into two equal halves $N_1$ and $N_2$. In each half, for every $T$-element subset $R$ of $[K]$, introduce $r$ voters with label $R$. Write $R_i$ for the label of voter $i$. Formally,
\[
    N=[2]\times\binom{[K]}{T}\times[r].
\]
Further, write $q$ for the quota at committee size $k_1$, that is, $q = \frac{n}{k_1} = 2r\binom{K-1}{T-1}$.

Next, we specify each candidate by the voters who approve it. These two families together form the candidate set:
\begin{itemize}
    \item \emph{Flexible candidates.}
    For every set $S$ of $q$ voters contained in one half, introduce $T$ distinct candidates approved by exactly the voters in $S$. The set of flexible candidates is
    \[
        C_{\mathrm{flex}} =\bigl\{(S,v): S\in\textstyle\binom{N_1}{q} \cup \binom{N_2}{q},\ v\in[T]\bigr\}.
    \]

    \item \emph{Efficient candidates.}
    For each index $\ell\in[K]$, let
    \[
        B_\ell=\{i\in N:\ell\in R_i\}
    \]
    be its \emph{base support}. Exactly $r \binom{K-1}{T-1} = q/2$ voters in each half have labels containing $\ell$, so $|B_\ell|=q$. Put $b=q/r$. For every set $E$ of $b$ voters outside $B_\ell$, introduce an efficient candidate approved by exactly the voters in $B_\ell\cup E$. Thus,
    \[
        C_{\mathrm{eff}} =\bigl\{(\ell,E): \ell\in[K],\ E\in\textstyle\binom{N\setminus B_\ell}{b}\bigr\}.
    \]
    We call approvals from $B_\ell$ \emph{base approvals} and those from $E$ \emph{additional approvals}. 
\end{itemize}

Consider any ranking $\pi$. Suppose that $\pi[k_t]$ satisfies EJR for each $t\in[T]$.
Under this hypothesis we will prove that $\pi[K]$ violates wPO.

Let $D_t$ be the number of flexible winners in $\pi[k_t]$ divided by $k_1$, that is, the cumulative number of flexible winners measured in units of one step. 
We first show that EJR forces $D_T>11r/10$. Each flexible winner has fewer supporters than an efficient candidate, so this bound gives us enough additional approvals so that we can then construct a committee that strictly improves every voter's utility.

For a uniformly random voter $I$, let $U_t=u_I(\pi[k_t])$.
All expectations with respect to $I$ are simply averages over the electorate. In particular, $\E U_t$ is the average utility at prefix $k_t$. The argument is entirely deterministic.

For convenience, we set $k_0=D_0=U_0=0$, corresponding to the empty prefix. With this convention, both inequalities in \Cref{eq:ejr-excess} also hold with equality at $t=0$.

\begin{claim}
    Fix $t\in[T]$ and suppose that $\pi[k_t]$ satisfies EJR.
    Then $\E U_t=t+(t-D_t)/r$, and the expected shortfall and excess relative to $t$ satisfy
    \begin{equation}\label{eq:ejr-excess}
        \E\pos{t-U_t}\le\frac{2t}{k_1},
        \qquad
        \E\pos{U_t-t}\le\frac{t-D_t}{r}+\frac{2t}{k_1}.
    \end{equation}
\end{claim}

\begin{proof}
    Counting approvals by candidate gives
    \[
        \begin{aligned}
            \E U_t = \frac{k_1D_tq+k_1(t-D_t)(q+b)}{n}
            & = \frac{k_1\bigl(D_t+(t-D_t)\bigr)q}{n} +\frac{k_1(t-D_t)b}{n}\\
            & = t \frac{k_1q}{n}+(t-D_t)\frac{k_1b}{n}\\
            & = t + \frac{t-D_t}{r}.
        \end{aligned}
    \]
    In each of the two halves, fewer than $q=t\, n/k_t$ voters have utility below $t$. Otherwise, $q$ such voters would share $T\ge t$ flexible candidates and form a $t$-cohesive group with no member approving $t$ winners. 
    Hence, the expected shortfall for a uniformly random voter is the total shortfall divided by $n$, so
    \[
        \E\pos{t-U_t}\le\frac{2qt}{n}=\frac{2t}{k_1},
        \qquad
        \E\pos{U_t-t} =\E(U_t-t)+\E\pos{t-U_t} \le\frac{t-D_t}{r}+\frac{2t}{k_1}.
    \]
\end{proof}

Combining these utility bounds with \Cref{lem:ejr-excess} gives a lower bound on the number of flexible winners selected in any block of $L$ steps. $L$ consecutive steps are also called a block of size $L$.

\begin{claim} \label{cl:d-t-block}
    Fix a positive integer $L$. For all sufficiently large $r$ and every integer $t$ with $L\le t\le T$, 
    \begin{equation}\label{eq:ejr-block}
        D_t-D_{t-L}\ge \frac{\sqrt L}{3}-\frac tr-\frac{4t}{k_1}.
    \end{equation}
\end{claim}

\begin{proof}
    Consider the $k_1L$ candidates added between prefixes $k_{t-L}$ and $k_t$, with $k_0=0$. Let $X_{\mathrm{base}}$ count the base approvals that the random voter $I$ receives from efficient winners in these steps. Since these approvals contribute to the utility gained in the block,
    \[
        X_{\mathrm{base}} - L \le U_t-U_{t-L}-L =(U_t-t)+(t-L-U_{t-L}).
    \]
    Thus, base approvals beyond $L$ either contribute to excess utility at the end of the block or make up for a shortfall at its start. Use $(x+y)_+ \le x_+ + y_+$ and apply \Cref{eq:ejr-excess} to obtain
    \begin{align*}
        \E\pos{X_{\mathrm{base}}-L} \le \E\pos{U_t-t}+\E\pos{t-L-U_{t-L}} \le \frac{t-D_t}{r}+\frac{2t}{k_1}+\frac{2(t-L)}{k_1} \le \frac tr+\frac{4t}{k_1}.
    \end{align*}

    To apply \Cref{lem:ejr-excess}, we need a list of $k_1L$ indices.
    The efficient winners supply only $k_1L-Q$ entries, where $Q=k_1(D_t-D_{t-L})$ is the number of flexible winners in the block.
    We append $Q$ copies of index $1$ to reach the required length. The sampling lemma allows repeated indices, so we can use $1$ for every appended entry, even if some efficient winners already have index $1$.
    
    For the fixed ranking $\pi$, the completed list is independent of the choice of the random voter $I$. Let $X$ count the entries in this list that belong to $R_I$. The original entries contribute exactly $X_{\mathrm{base}}$ hits, while the appended entries contribute $Q$ hits if $1\in R_I$ and zero otherwise. Thus,
    \[
        X-X_{\mathrm{base}}= Q \mathbf{1}_{\{1 \in R_I\}},
        \qquad
        \E(X-X_{\mathrm{base}}) = \frac{Q}{k_1}=D_t-D_{t-L}.
    \]
    
    Since $R_I$ is a uniformly random $T$-element subset of $[k_1T]$ and the completed list has $k_1L$ entries, we can apply \Cref{lem:ejr-excess} with $(s,h,\ell)=(k_1,T,L)$. As both $k_1$ and $T$ tend to infinity with $r$, we obtain $\E\pos{X-L}\ge\sqrt L/3$ for every fixed $L$ and all sufficiently large $r$. Each appended hit increases the positive part by at most one, so $\pos{X-L}\le\pos{X_{\mathrm{base}}-L}+(X-X_{\mathrm{base}})$.
    Taking expectations and using the upper bound on the actual excess gives
    \[
        \frac{\sqrt L}{3} - (D_t-D_{t-L})
        \le \E \pos{X_{\mathrm{base}}-L}
        \le \frac t r + \frac{4 t}{k_1}.
    \]
    Rearranging gives \Cref{eq:ejr-block}. 
\end{proof}

Thus, for every fixed block length $L$ and all sufficiently large $r$, the bound in \Cref{eq:ejr-block} holds simultaneously for all $L\le t\le T$. We now choose disjoint blocks of different lengths so that the lower bound is positive in each block, and sum their contributions to bound $D_T$.
    
\begin{claim}\label{cl:ejr-many-flexible}
    Every ranking satisfying EJR at $k_t$ for all $t\in[T]$ has $D_T>11r/10$.
\end{claim}

\begin{proof}
    Starting after step $r/2$, build a sequence of consecutive blocks.
    For $y=1,2,4,\ldots,2^{89}$ in this order, append $r/(72y)$ blocks of length $L=36y^2$. The number of blocks is an integer because $72y$ divides $r$.
    The blocks appended for a given $y$ cover $\frac{r}{72y}\cdot 36y^2=\frac{ry}{2}$ steps.
    
    The first blocks, for $y=1$, therefore take us from step $r/2$ to step $r$. Each time $y$ doubles, the preceding block ends at step $ry/2$, and the new blocks take us to step $ry$. The last
    block ends at step $T=r2^{89}$.

    A block of length $L=36y^2$ thus ends at some step $t\le ry$.
    Since $\sqrt{L}/3=2y$, the bound \Cref{eq:ejr-block} gives
    \[
        D_t-D_{t-L}
        \ge 2y-y-\frac{4ry}{k_1}
        =\left(1-\frac{4r}{k_1}\right)y.
    \]
    The $90$ block lengths $36y^2$ are fixed independently of $r$. We can therefore choose a single sufficiently large multiple of $72\cdot 2^{89}$ so that \Cref{lem:ejr-excess} applies with $(s,h,\ell)=(k_1,T,36y^2)$ at every stage. For a fixed $y$, each of the $r/(72y)$ consecutive blocks increases $D_t$ by at least $(1-4r/k_1)y$. Adding these increases gives a total of at least
    \[
        \frac{r}{72y}\left(1-\frac{4r}{k_1}\right)y
        =\frac{r}{72}\left(1-\frac{4r}{k_1}\right).
    \]
    The blocks are consecutive, so their increments sum to $D_T - D_{r/2}$. Summing the lower bounds over the $90$ values of $y$ gives
    \[
        D_T \ge D_T - D_{r/2} \ge \frac54r\left(1-\frac{4r}{k_1}\right)
        = \frac54r\left(1-\frac{4r}{(r2^{89})^2}\right) 
        = \frac54r\left(1-\frac{4}{r2^{178}}\right)
        >\frac54r\left(1-\frac{3}{25}\right)
        = \frac{11}{10}r.
    \]
\end{proof}

We finally show that EJR at size $K$ and the lower bound on the number of flexible winners imply a violation of wPO at step $T$, that is, at committee size $K$.

\begin{claim}\label{cl:ejr-replacement}
    If $\pi[K]$ satisfies EJR and $D_T>11r/10$, then $\pi[K]$ violates wPO.
\end{claim}

\begin{proof}
    We construct $W'$ by choosing one efficient candidate $(\ell,E_\ell)$ for each $\ell\in[K]$.
    This gives voter $i$ exactly $T$ base approvals, one for each index in $R_i$. Giving voter $i$ strictly higher utility than in $\pi[K]$ requires at least $e_i=\pos{u_i(\pi[K])+1-T}$ additional approvals from indices outside $R_i$. We first establish the two bounds used in our later flow construction:
    \[
        \text{(i)}\quad e_i \le K - T \quad\text{for all } i \in N,
        \qquad
        \text{(ii)}\quad \sum_{i\in N} e_i\le b (K - T).
    \]

    For \emph{(i)}, suppose all flexible winners have their support in $N_1$; the argument for $N_2$ is symmetric. Every winner contributes at least $q/2$ approvals in $N_1$, and each flexible winner contributes a further $q/2$. Since there are $k_1D_T$ flexible winners, the mean utility in $N_1$ is at least $\frac{Kq/2+k_1D_Tq/2}{n/2}=T+D_T$.
    Thus,
    \[
        \E[\pos{U_T-T}] \ge\frac1n\sum_{i\in N_1}\bigl(u_i(\pi[K])-T\bigr) \ge \frac{D_T}{2}>\frac{11r}{20}.
    \]
    But \Cref{eq:ejr-excess} gives $\E[\pos{U_T-T}]\le T/r+2T/k_1\le r/72+1/50<11r/20$, using $T=r2^{89}$, $r\ge72\cdot2^{89}$, and $k_1\ge100T$. Therefore, each half supports at least one flexible winner. Every voter misses a flexible winner supported in the other half, so $u_i(\pi[K])\le K-1$ and $e_i\le K-T$.

    For \emph{(ii)}, \Cref{eq:ejr-excess} and $D_T>11r/10$ give
    \begin{align*}
        \frac1n\sum_{i\in N}e_i
        \le 1+\E\pos{U_T-T}
        \le 1+\frac{T-D_T}{r}+\frac{2T}{k_1}
        < \frac Tr-\frac1{10}+\frac{2T}{k_1}
        < \frac Tr-\frac{T}{rk_1}
        = \frac{b (K-T)}{n}.
    \end{align*}
    The final strict inequality follows from $2T/k_1 + T/(rk_1) \le 3/100 < 1/10$.

    To construct $W'$, we choose one efficient candidate $(\ell,E_\ell)$ for each index $\ell\in[K]$. The choice of $E_\ell$ determines which voters receive an additional approval from that candidate. We use a flow network to choose these sets.
    
    The network has a source, a node for each voter, a node for each index, and a sink. The edge from the source to voter $i$ has capacity $e_i$. There is an edge of capacity one from voter $i$ to index $\ell$ if $\ell\notin R_i$, since only then can $i$ belong to $E_\ell$. Each index has an edge of capacity $b$ to the sink.
    
    To show that the network can meet all demands, send $x_{i\ell}=e_i/(K-T)$ from voter $i$ to each of their $K-T$ eligible indices. Voter $i$ sends a total of $e_i$, and each eligible edge carries at most one unit because $e_i\le K-T$. Each index receives at most $\sum_i e_i/(K-T)\le b$ units. This gives a feasible fractional flow of value $\sum_i e_i$, which equals the total capacity leaving the source.
    
    By max-flow integrality, there is an integral flow of the same value. It saturates every source--voter edge, so voter $i$ sends one unit to each of $e_i$ distinct eligible indices. For each index $\ell$, include in $E_\ell$ every voter who sends one unit to $\ell$. At most $b$ voters are assigned to $\ell$, and all lie outside $B_\ell$. If fewer than $b$ are assigned, add other voters from $N\setminus B_\ell$ until $|E_\ell|=b$.
    
    The candidate $(\ell,E_\ell)$ exists by construction and is approved by every voter in $B_\ell\cup E_\ell$. We therefore select
    \[
        W'=\{(\ell,E_\ell):\ell\in[K]\}.
    \]
    This committee has size $K$. Every voter $i$ approves exactly $T$ winners through their base supports and at least $e_i$ further winners through the sets $E_\ell$. Hence, $u_i(W') \ge T + e_i \ge u_i(\pi[K]) + 1$.
\end{proof}

\Cref{cl:ejr-many-flexible,cl:ejr-replacement} prove \Cref{thm:ejr}.
Note that our construction produces a very large instance. We choose its parameters so that the asymptotic sampling bound applies at every block length used in the proof. 
Lastly, \Cref{lem:chain}(i) gives the corresponding impossibility for committee rules.

\begin{corollary}\label{cor:ejr}
    No approval-based committee rule satisfies EJR, weak Pareto optimality, and either \ref{cm:up} or \ref{cm:down}.
\end{corollary}

\section{Discussion}\label{sec:discussion}

Committee monotonicity can put proportionality and efficiency in conflict. We show that there is an approval profile for which every ranking that satisfies JR at two specified committee sizes has a Pareto-dominated prefix. For weak Pareto optimality, we construct \textsc{Minimax-Coverage}, a polynomial-time rule that guarantees prefix-JR and even gives an additive wfPO bound on every profile. Note that this bound is profile-dependent and can approach one as $b^*$ tends to zero. We can achieve exact prefix-wfPO when $b^* \ge 1/2$. 
This includes every profile on which two candidates can cover all voters, since assigning probability $1/2$ to each is feasible in the maximin dual at value $1/2$. It would be interesting to determine, if it exists, a universal constant $\varepsilon<1$ such that every profile admits a ranking satisfying prefix-JR and $\varepsilon$-additive wfPO at every prefix.

Our second impossibility result rules out strengthening prefix-JR to prefix-EJR while retaining prefix-wPO. A natural question is how far the efficiency requirement can be weakened while preserving this impossibility. This further points to the broader question of whether every approval profile admits a prefix-EJR ranking. We leave open the intermediate question of whether prefix-wPO and prefix-PJR are compatible.

\section*{Acknowledgements}

Both authors acknowledge support from the Deutsche Forschungsgemeinschaft (DFG) under grant BR 2312/14-1. 

\paragraph{AI assistance.}
We used GPT Astra 6.3 to obtain initial proofs of the main theorems. We verified, simplified, and reorganized those proofs. We wrote the manuscript and used Claude Opus 5.5 and GPT Sol 6.2 to refine the exposition and check the draft.

\end{document}